# Uncertainty Evaluation of the NIM-Yb+1 Ytterbium Ion Optical Frequency Standard

**Shaoyang Dai[1,2,3,*], Chaowei Wang[4], Yani Zuo[1,2,3], Kun Liu[1,2], Shiying Cao[1,2,3], Tairan Wang[5], Youyuan Chen[6], and Fang Fang[1,3*]**

[1] National Institute of Metrology (NIM), Beijing 100029, China
[2] Hefei National Laboratory, Hefei 230088, China
[3] Key Laboratory of Time and Frequency and Gravity Acceleration of State Administration for Market Regulation, Beijing 100029, China
[4] University of Science and Technology of China, Hefei 230026, China
[5] Tongji University, Shanghai 200092, China
[6] Beijing University of Posts and Telecommunications, 100876 Beijing, China

E-mail: daisy@nim.ac.cn, fangf@nim.ac.cn

## Abstract

A ytterbium ion optical standard NIM-Yb+1 has been developed at the National Institute of Metrology (NIM) in China. A single ytterbium ion is trapped in a gold-coated molybdenum end-cap ion trap and cooled to a temperature of 0.44 mK. The clock instability of $1.9\times10^{-15}/\tau^{-1/2}$ has been achieved via interleaved self-comparison, which is limited by the clock laser short term instability. The total systematic frequency shift of the electric-octupole (E3) $^2S_{1/2} \rightarrow {}^2F_{7/2}$ transition has been evaluated with a fractional uncertainty of $2.5\times10^{-18}$. The absolute frequency of the $Yb^+$/E3 transition was determined to be 642,121,496,772,645.33(22) Hz by referencing the optical clock transition frequency to the international PSF ensemble via the NIM6 cesium fountain clock, and is consistent with the 2025 BIPM recommended frequency.

## 1. Introduction

Optical atomic clocks exploit optical-frequency transitions in atoms or ions as frequency references [1-10]. Their fractional Type B uncertainties have reached the $10^{-19}$ level [11-16], representing an improvement of more than two orders of magnitude over the curent primary frequency standards - cesium fountain clocks [17-21], and they are widely recognized as the promising candidates for the next generation of primary frequency standard [22-24]. Beyond time and frequency metrology, optical clocks have broad applications in testing of general relativity [25-26], searching for time variation of fundamental physical constants [27], geodesy [28], and the exploration of dark matter and dark energy [29-30].

Among the various candidate species, $^{171}Yb^+$ ion has attracted considerable attention due to its intrinsic strengths and good agreement in intercomparisons[]. As one of the most promising candidates for the redefinition of the SI second, the ytterbium ion optical clock offers several distinct advantages: (1) It features two clock transitions [31-32] (E2 and E3), both of which serve as secondary representations of the second, enabling intra-clock frequency comparisons; (2) All required laser wavelengths are commercially available, and the ion can be directly laser-cooled [33]; (3) The cooling laser frequency is close to that required for the photodissociation frequency of $YbH^+$, allowing efficient dissociation of $YbH^+$ and thereby facilitating long-term stable trapping of $Yb^+$ ions [34-37]. The Physikalisch-Technische Bundesanstalt (PTB) in Germany and the National Physical Laboratory (NPL) in the UK have conducted pioneering research on $^{171}Yb^+$ optical clocks, achieving Type B uncertainties of $2.7\times10^{-18}$ [26] and $2.2\times10^{-18}$ [3], respectively. During the 2023 European optical clock comparison campaign, the frequency comparison between the $^{171}Yb^+$ optical clocks at PTB and NPL achieved an uncertainty of $7.7 \times 10^{-18}$ [38]. Meanwhile, the Siberian Branch of the Russian Academy of Sciences [39] and the Innovation Academy for Precision Measurement Science and Technology of the Chinese Academy of Sciences [40] are also developing $^{171}Yb^+$ optical clocks.

This paper presents the development of a $^{171}Yb^+$ optical clock NIM-Yb+1 at the National Institute of Metrology (NIM), China. Section 2 describes the experimental setup of the NIM-Yb+1 clock, and Section 3 outlines the clock’s operating sequence. Section 4 presents the evaluations of systematic frequency shifts and their associated uncertainties for the E3 transition. Section 5 reports the absolute frequency measurement via NIM6 Cs fountain clock, and Section 6 summarizes the results.

## 2. Description of the apparatus design

The design, operating principles and preliminary results of the NIM-Yb+1 ytterbium ion optical clock have been presented and discussed in Refs. [41-48]. The main features are summarized below.

### 2.1 Physical package

The NIM-Yb+1 clock employs an end-cap ion trap made of gold-coated molybdenum, a material with high thermal conductivity that helps reduce the blackbody radiation (BBR) shift [49]. Symmetric radio-frequency (RF) electrodes generate a high-voltage RF field to form a Paul trap for confining a single $Yb^+$ ion. The drive frequency is 15.179 MHz and the RF voltage amplitude is 620 V. The RF voltage is boosted by a helical resonator with a quality factor Q of about 150. A pair of end-cap electrodes and two pairs of compensation electrodes (perpendicular to the RF electric-field plane) are used to adjust and optimize the DC electric field near the ion position. Six DC voltages are low-pass filtered with a cutoff frequency of 3 Hz and applied to the pair of end-cap electrodes and two pairs of compensation electrodes to minimize micromotion of the ion.

The vacuum system is enclosed within a two-layer magnetic shield, and three pairs of orthogonal magnetic field coil defines the magnetic field orientation at the ion position. During the cooling stage, the magnetic field is set to approximately 0.3 mT to optimize Doppler cooling efficiency. During clock interrogation, the field is reduced to 3 μT to minimize $2^{nd}$ Zeeman shifts and its related uncertainty.

The ion fluorescence is collected by a pair of identical aspheric lenses. A portion of the light is coupled via a 40× microscope objective to an electron-multiplying charge-coupled device (EMCCD) for imaging, while the rest is directed to a single-photon counter for fluorescence detection.

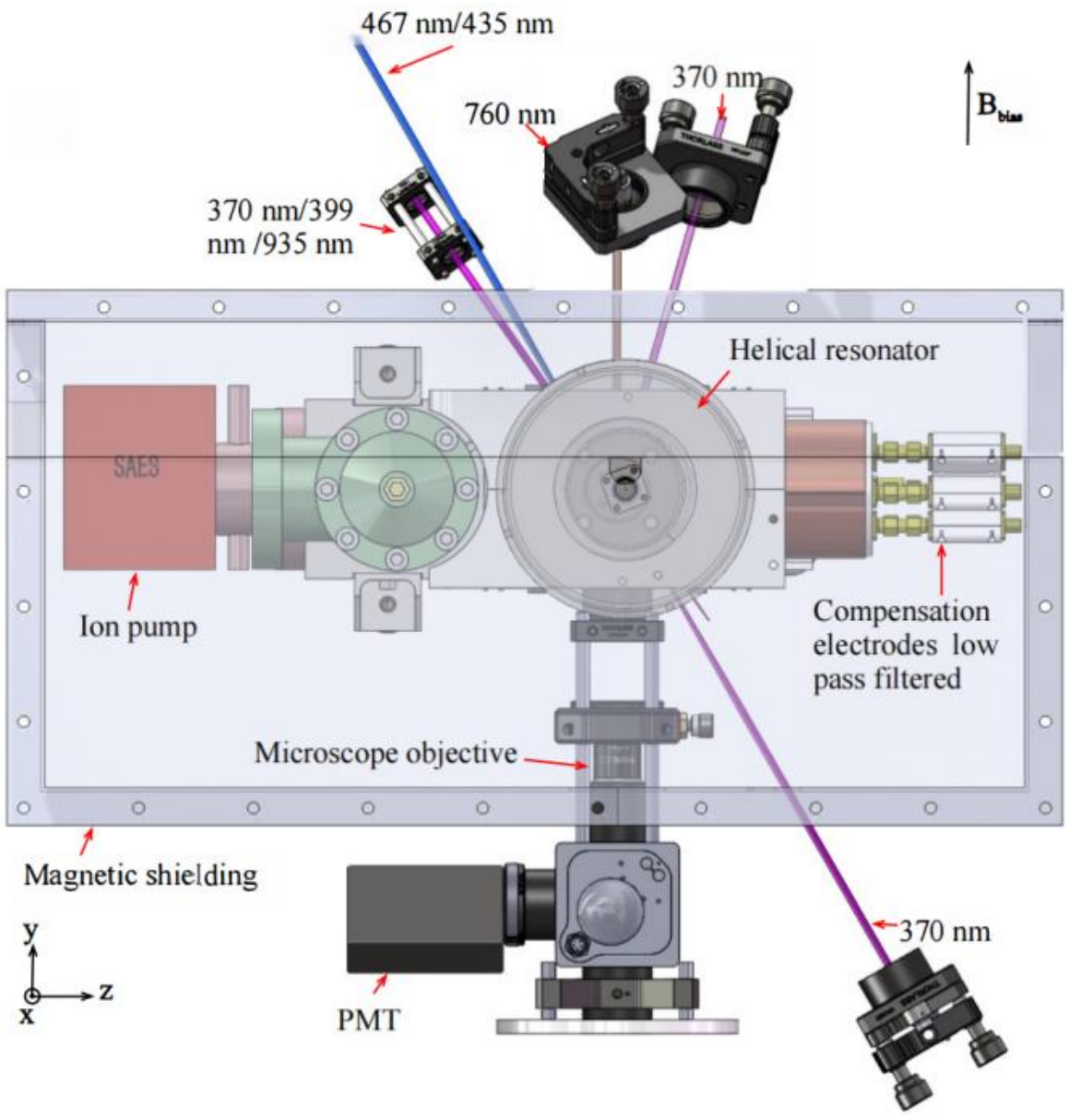

**Figure 1.** Physical package of NIM-Yb+1. The three-dimensional drawing shows the vacuum system and the optical layout for beams delivery into the vacuum chamber.. The 370 nm, 935 nm and 399 nm beams are delivered through a photonic crystal fiber and focused at the trap center. The 435 nm and 467 nm beams are overlapped via a dichroic beamsplitter, propagate perpendicular to the x axis, and focused at the trap center,. The 760 nm beam propagates downward, inclined by about 40° with respect to the y–z plane. A further pair of 370 nm beams, separately tilted 90° and 165° relative to the first 370 nm beam, is used for three-dimensional micromotion detection.

### 2.2. Laser system set-up

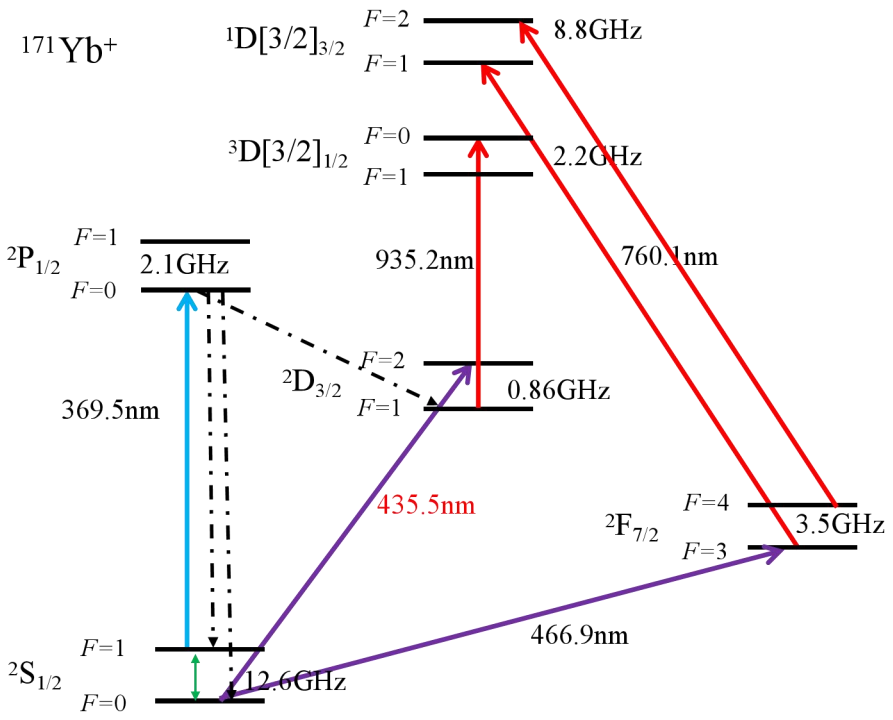

**Figure 2.** Energy-level diagram of the $^{171}Yb^+$ ion.

Ytterbium ions are produced by photoionization, with 399 nm and 370 nm lasers, of ytterbium atoms of natural isotopic abundance emitted from a heated source to the trap center.

The 370 nm laser also serves as the cooling laser. It is generated by frequency tripling of an 1108 nm fiber laser. The 1108 nm laser is locked to an erbium-doped femto-second optical frequency comb [43], which is referenced to a hydrogen maser. Thus, the resulting 370 nm laser is stabilized 10 MHz red-detuned from the $^2S_{1/2}$ (F=1) → $^2P_{1/2}$(F=0) transition. A 2.1 GHz electro-optic modulator (EOM) generates sidebands for the $^2S_{1/2}$ (F=1)→$^2P_{1/2}$(F=1) transition, and a 14.7 GHz EOM generates sidebands for the $^2S_{1/2}$ (F=0)→$^2P_{1/2}$ (F=1) transition, enabling ion cooling and state preparation. The 935 nm and 760 nm repumping lasers are distributed feedback (DFB) lasers, with their frequencies stabilized using wavemeter (HighFinesse WS8-2). A 3.1 GHz EOM generates the required sidebands for the 935 nm laser, while two 760 nm lasers are independently locked to their respective transition frequencies to overcome the limited output power of a single laser. The 370 nm, 399 nm, and 935 nm laser beams are delivered to the trap center through one photonic crystal fiber (PCF), with the 370 nm beam focused to a spot diameter of approximately 40 μm. The 760 nm beam is delivered separately via a polarization-maintaining fiber and focused to a spot diameter of about 50 μm.

### 2.3. Ultra-Stable Lasers

The clock laser system provides two ultra-stable lasers to probe the E2 and E3 clock transitions of $^{171}Yb^+$. The E2 transition, $^2S_{1/2}(F = 0) \rightarrow {}^2D_{3/2}(F = 2)$, is interrogated with a 435.5 nm laser, whereas the E3 transition, $^2S_{1/2}(F = 0) \rightarrow {}^2F_{7/2}(F = 3)$, is interrogated with a 467 nm laser. Both clock laser beams are generated by frequency doubling cavity-stabilized near-infrared lasers.

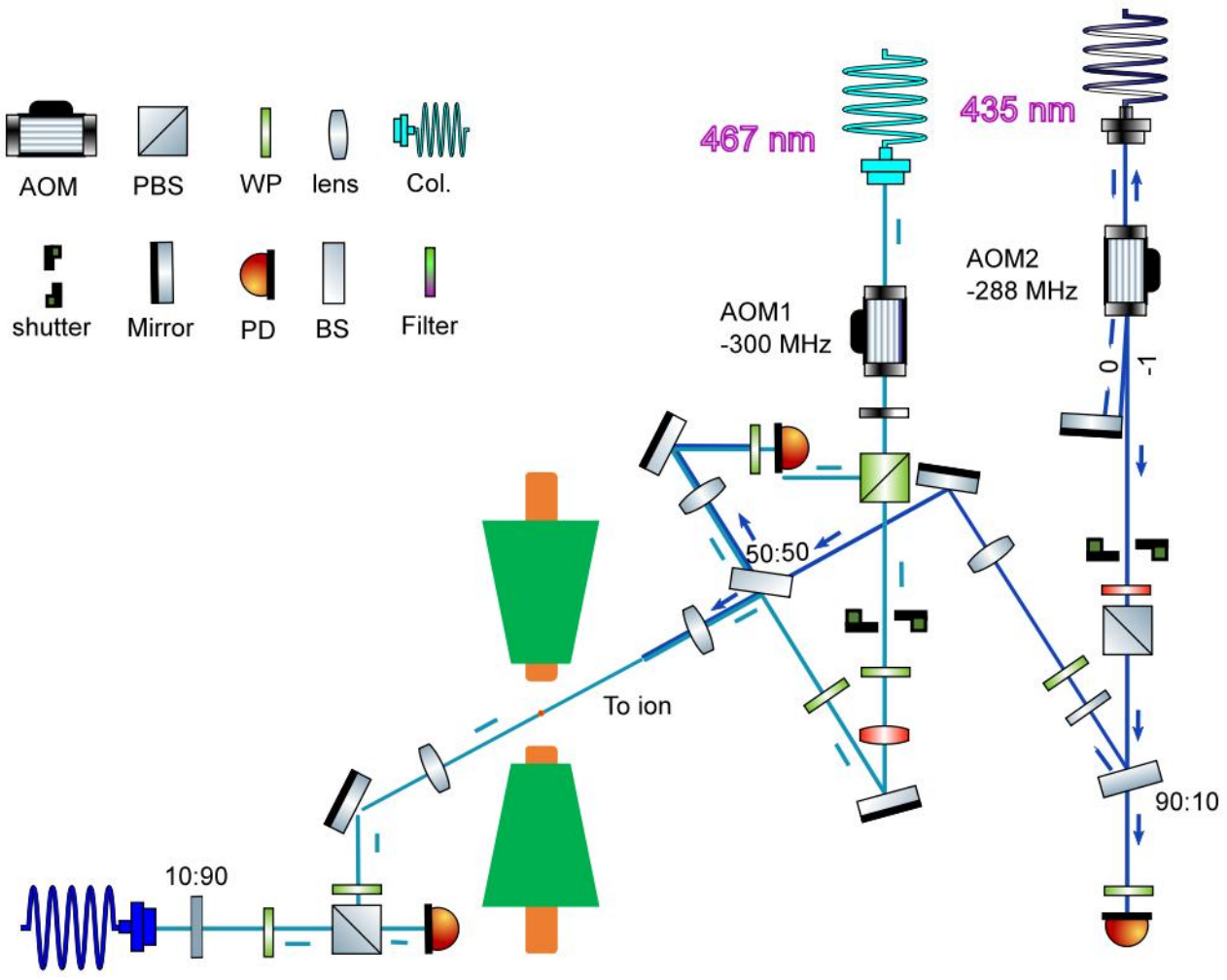

**Figure 3.** Optical path of the clock lasers to the trapped ion. Polarizing beam splitter (PBS), acousto-optic modulator (AOM), photodiode (PD), beamsplitter (BS), waveplate (WP), collimator (Col.).

For the E2 transition, an 871 nm external-cavity diode laser is locked to a high-finesse, 100-mm-long ultra-low-expansion (ULE) glass reference cavity using the Pound–Drever–Hall (PDH) technique. The cavity is housed in a vacuum chamber with active temperature stabilization and passive thermal shielding to suppress environmentally induced resonance frequency fluctuations. The laser frequency is stabilized via fast feedback to the laser current and slow feedback to the piezoelectric actuator, while active fiber-noise cancellation suppresses phase noise introduced by the optical delivery link [44]. The stabilized 871 nm light is frequency doubled to generate the 435.5 nm clock interrogation beam. A direct comparison of the 871 nm laser against a femtosecond optical frequency comb referenced to an ultra-stable 698 nm laser yielded a fractional frequency instability below $2 \times 10^{-15}$ for averaging times of 1–100 s [46].

For the E3 transition, a 934 nm laser is locked by the PDH technique to a temperature-stabilized, 200-mm-long ULE reference cavity. Its frequency-doubled output at 467 nm is used to interrogate the $^2S_{1/2}(F = 0) \rightarrow {}^2F_{7/2}(F = 3)$ transition [43].

The clock laser is delivered to the ion trap via optical fiber. For the 467 nm laser, the beam reflected from the fiber end face is used for fiber-noise cancellatoin, while for the 435 nm laser, the reflected zero-order beam from the acousto-optic modulator (AOM) is used. The optical path before the ion trap is shown in Fig. 3. The clock laser power is stabilized by feedback from a photodetector monitoring a fraction of the beam.

## 3. Operation of the optical frequency standard

The operational sequence of the optical clock is automated by a LabVIEW-based control system and comprises four main phases: ion cooling, state preparation, interrogation of the clock transition, and state detection.

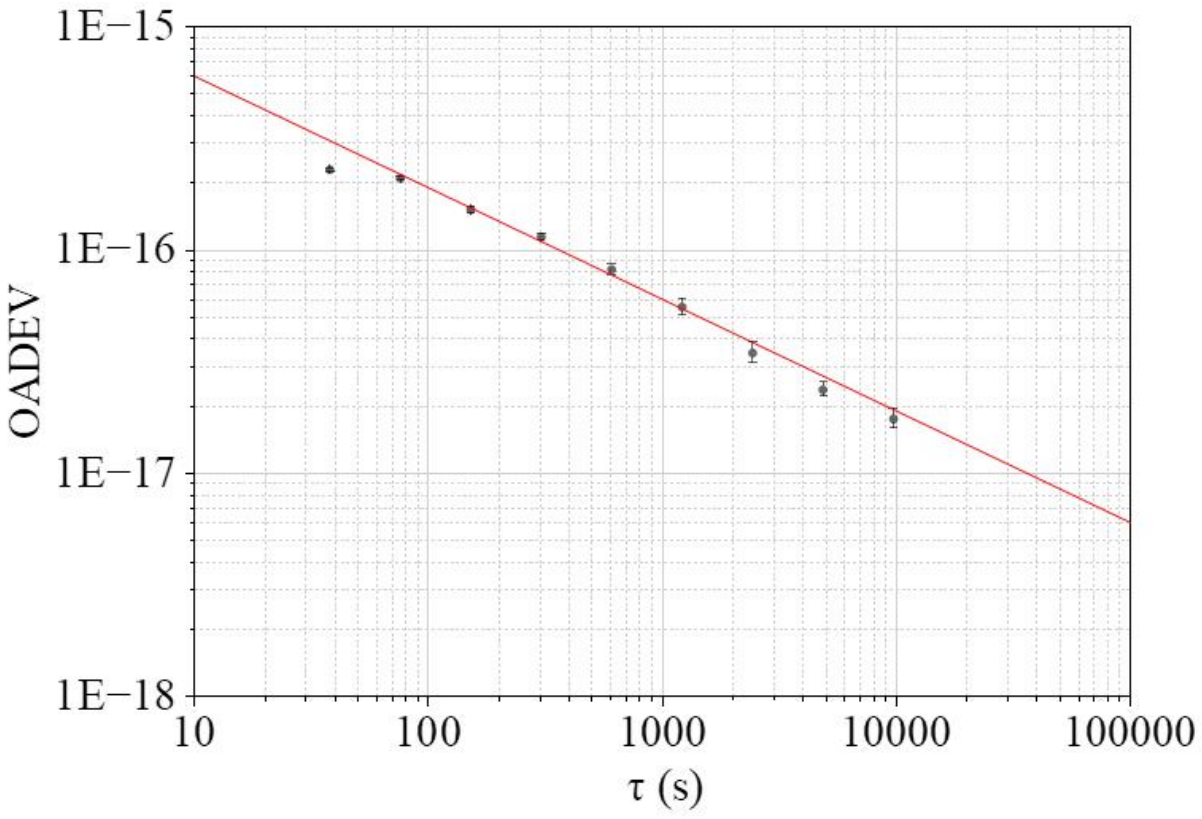

**Figure 4.** Fractional frequency instability of the E3 transirtion of NIM-Yb+1 with a interrogation duration of 400 ms measured by in-loop time-division self-comparison.

In the cooling stage, a Doppler cooling laser is employed to cool the ion to a temperature of 0.44(3) mK. The ion is subsequently prepared in the $^2S_{1/2}$ (F=0) ground state via optical pumping. It is then interrogated by the clock laser, and the occurrence of the clock transition is inferred from the fluorescence signal recorded by the photodetector. For the E2 transition, the clock pulse duration is typically 30 ms, whereas for the E3 transition, pulse durations of up to 400 ms can be achieved. The in-loop time-division self-comparison of NIM-Yb+1 yields a fractional frequency instability of $1.9 \times 10^{-15}\, \tau^{-1/2}$ (Fig. 4).

To reduced the $2^{nd}$ order Zeeman shift, the magnetic field is ramped down to approximately 3 μT before clock interrogation and ramped back to 300 µT afterward. A settling period of 30 ms is applied after the down-ramp to ensure field stability during interrogation, and a 3 ms hold follows the up-ramp. The timing sequence for NIM-Yb+1 is shown in Fig. 5.

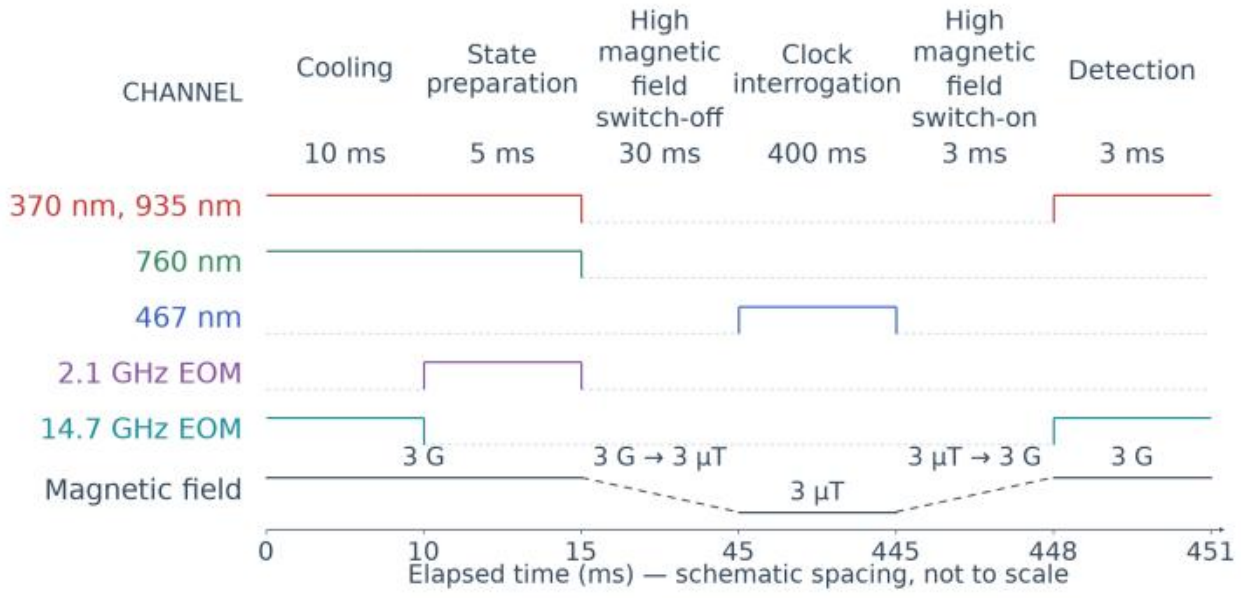

**Figure 5.** Sequence diagram for NIM-Yb+1. Sequence: (i) Doppler cooling and optical pumping into the clock state; (ii) clock interrogation with 467 nm clock laser; (iii) state detection, with 370 nm cooling light and 760 nm repumping light applied simultaneously and the fluorescence signal being detected.

## 4. Systematic frequency shifts

The uncertainty of the measured clock frequency is limited by systematic frequency shifts arising from ion motion, electric fields, magnetic fields, optical fields, and collisions with background gas, etc. The evaluation of individual systematic shifts and their related uncertainties are described below.

**Second-order Doppler shift：** The second-order Doppler shift arises from the ion's motion, which mainly consists of secular motion and micromotion [50].

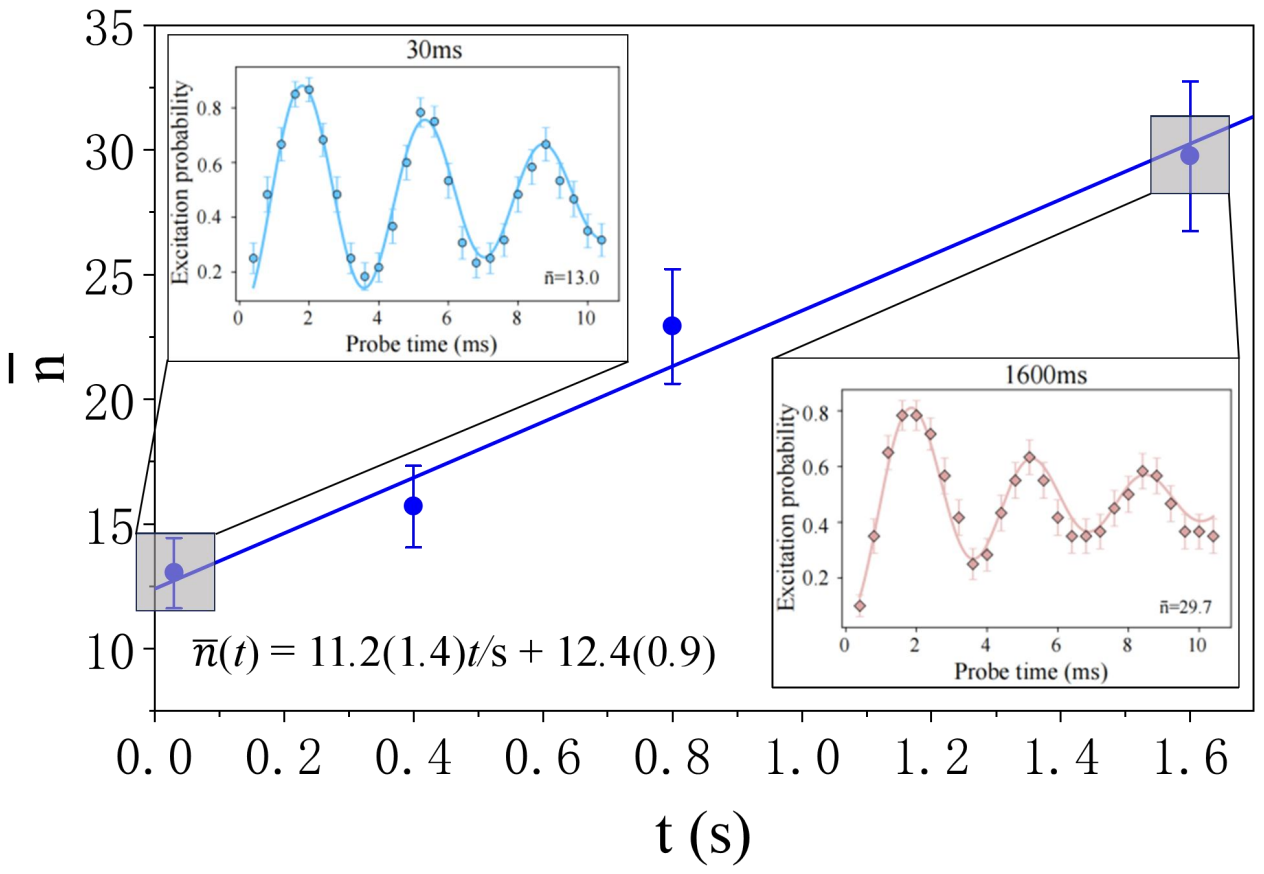

**Figure 6.** Evolution of the mean vibrational quantum number as a function of the waiting time after cooling. The inset shows the Rabi oscillation curves at the 30 ms and 1600 ms waiting times respectively.

The secular-motion-related frequency shift was calculated from the ion temperature measured by the Rabi oscillation method[51, 52], and the corresponding uncertainty was evaluated. The trap's RF amplitude was optimized by measuring the heating rate and initial temperature at different RF amplitudes. At an RF voltage of 620 V, the average effective temperature of the ion is 0.57(4) mK when the E3 clock pulse duration is 400 ms . To minimize excess micromotion, photon–RF correlation measurements [50,53] were performed along three cooling-beam directions with distinct wave vectors as shown in Fig.1. The normalized fluorescence modulation indices arising from excess micromotion along all three beam directions were reduced to 1% or below. A feedback control scheme was further implemented to compensate for long-term drifts in excess micromotion. Combining the contributions from secular motion and micromotion, the total fractional second-order Doppler frequency shift for the E3 transition is evaluated to be $-9.3(6)\times10^{-19}$. The detailed evaluation procedure is provided in Ref. [48]

**Blackbody Radiation Shift：** The BBR shift originates from off-resonant coupling between the background blackbody radiation field and both states of the clock transition. It can be expressed as [54]:

$$\Delta v_{clock} = \frac{-1}{4\varepsilon_0 \pi^3 c^3} \int_0^{\infty} \Delta\alpha_{clock}(\omega) \frac{\omega^3}{e^{\frac{t\omega}{k_B T}} - 1} d\omega \tag{1}$$

where $\Delta\alpha_{clock}(\omega)$ is the differential polarizability between the ground and excited clock states. Under the approximation of a constant scalar polarizability, the BBR shift is given by:

$$\Delta v_{BBR}(T) = -\frac{1}{2h} \Delta\alpha_{s1}^{dc} \left\langle E^2(T) \right\rangle (1 + \eta(T)) \tag{2}$$

where $\eta$ is the temperature-dependent dynamic correction factor, $\Delta\alpha_{s1}^{dc}$ is the static differential scalar polarizability for E3. For the $^{171}Yb^+$ E3 transition, $\eta$ is -0.00247(16) at a temperature of 299.6 K [2,53,54]. $\left\langle E^2(T) \right\rangle$ is the mean-square electric field generated by BBR [2,3]:

$$\left\langle E^2(T) \right\rangle = 8\pi^5 (k_B T)^4 / \left[ 15\varepsilon_0 (hc)^3 \right] \tag{3}$$

where T is the effective temperature at the ion position, $\varepsilon_0$ is the vacuum permittivity, $h$ is Planck's constant, and $k_B$ is Boltzmann's constant.

In the vacuum chamber of the duplicate system at room temperature, the effective temperature at the ion-trap center was determined to be 296.58 K using an infrared thermometer and calibrated platinum resistance thermometers (PRTs) in conjunction with finite-element analysis (FEA). The maximum-to-minimum temperature difference was 3.65 K, and the chamber temperature was calculated to be 296.58 ± 0.19 K with uniform-distribution assumption.

In the main experiment, calibrated PRTs were used to monitor the surface temperature of the vacuum chamber. The spatial distribution of the PRTs is shown in Fig. 7. Nine PRTs were distributed osver the vacuum chamber surface.

The helical resonator exhibited the highest temperature in the physical system, whereas the region adjacent to the vacuum valve was the coldest. Based on the characterization of the duplicate system, the viewport temperature was found to exceed that of the chamber bottom; consequently, no PRTs were mounted on the viewports of the experimental chamber, to minimize obstruction to laser access. The temperature measurement results are presented in Fig. 8, yielding a chamber temperature of 297.82 ± 0.63 K. The chamber temperature is 1.24 K higher than that of the duplicate system; accordingly, the effective temperature at the ion-trap center is inferred to have risen by the same amount, to 297.82 K. Applying the maximum and minimum temperature deviations to the chamber temperature yields a total temperature range of 4.91 K. The uncertainty in the effective temperature at the ion-trap center was evaluated to be 1.42 K.

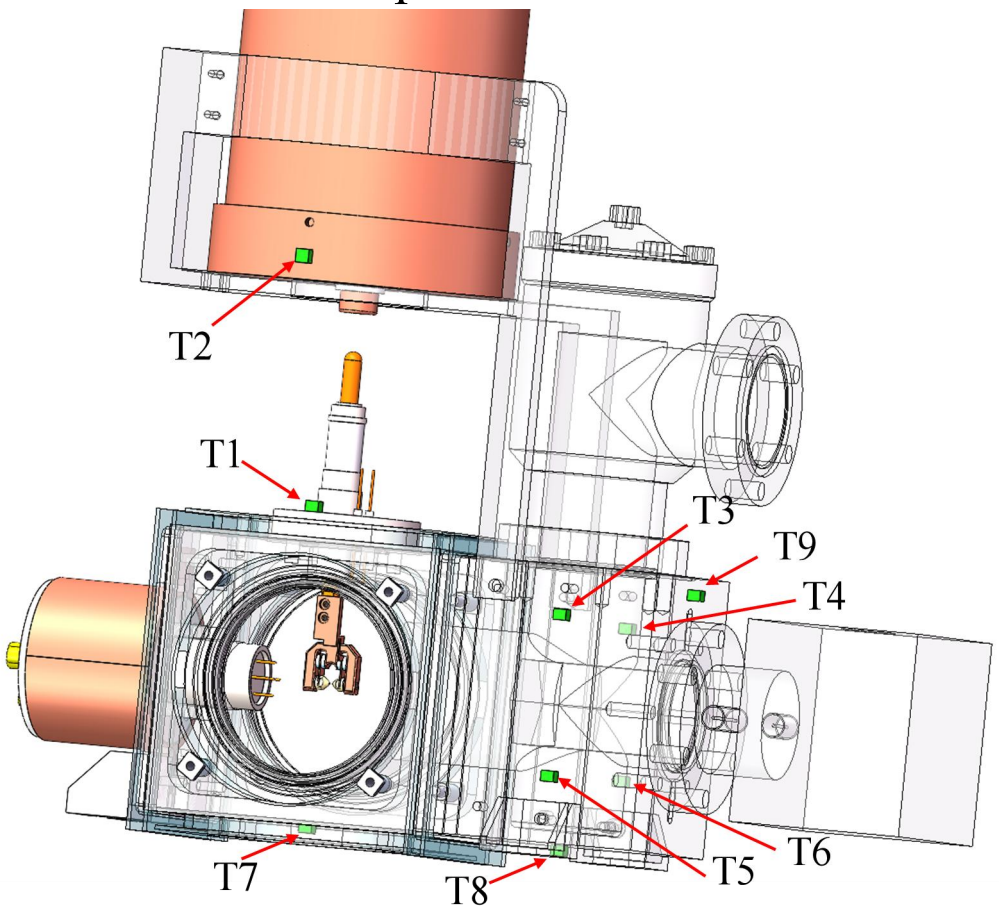

**Figure 7.** Schematic of the distribution of calibrated platinum resistance thermometers (T1~T9) on the vacuum chamber. T1 is mounted on the surface of the rf electrode flange; T2 is attached to the surface of the helical resonator; T3－T6 are arranged symmetrically on the two side walls of the vacuum chamber below the vacuum valve; T7 and T8 are mounted on the lower surface of the chamber; and T9 is fixed to the chamber side wall facing the getter pump.

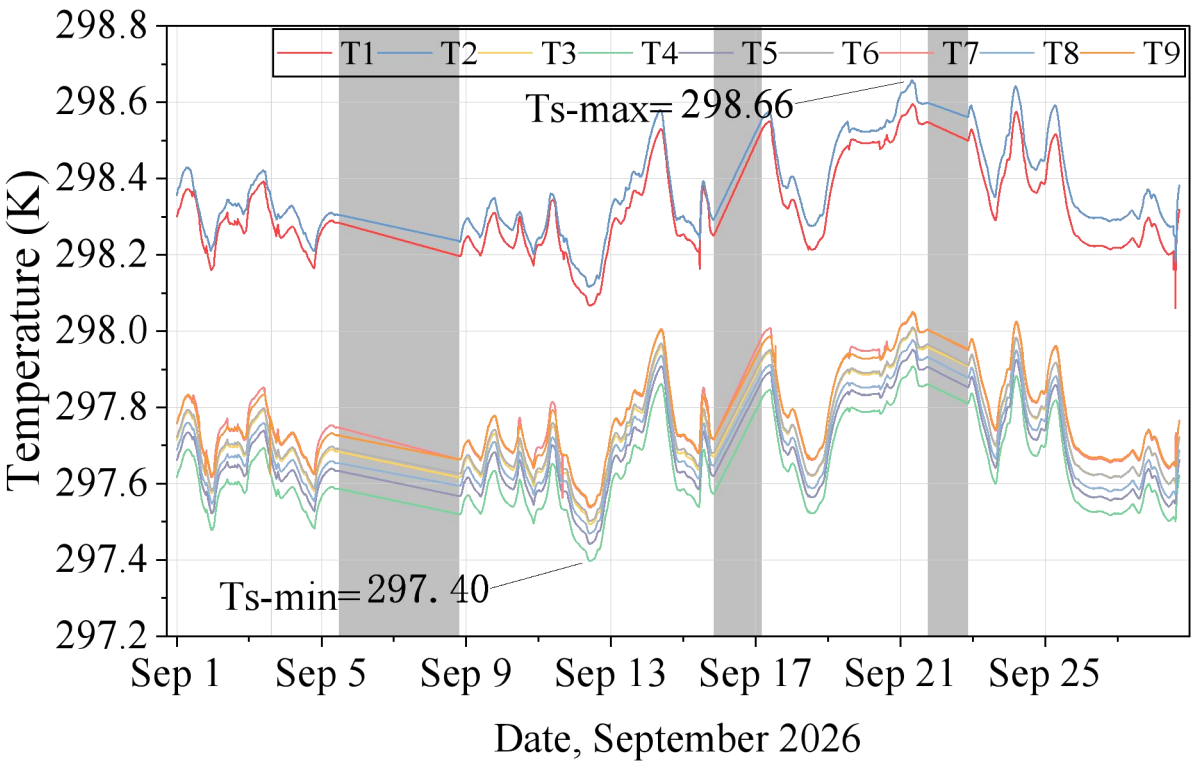

**Figure 8.** Vacuum chamber temperature monitoring: T1, temperature of the RF electrode flange; T2, temperature of the helical resonator; T3－T9, temperatures at various locations on the vacuum chamber.

The uncertainty in $\Delta\alpha_{s1}^{dc}$ also limits the precision of the BBR shift. For the E3 transition, whose differential scalar polarizability is $0.888(16) \times 10^{-40}$ $Jm^2/V^2$ [2], the fractional BBR shift was evaluated to be $-70.0 \times 10^{-18}$, with an uncertainty of $2.0 \times 10^{-18}$.

**Quadratic Zeeman Shift (DC):** The E3 clock transition of the $^{171}Yb^+$ optical clock $^2S_{1/2}$ (F=0, $m_F=0$)→$^2F_{7/2}$ (F=3, $m_F=0$) connects two $|m_F=0\rangle$ states and is therefore insensitive to the first-order Zeeman effect. Consequently, only the second-order Zeeman effect needs to be evaluated. The quadratic Zeeman shift can be separated into DC and AC contributions arising from static and oscillating magnetic fields, respectively.

For an ion in a static magnetic field B, the DC quadratic Zeeman shift is given by:

$$\Delta v_{Zee.DC} = k_{ge} B_{DC}^2 \tag{4}$$

where $k_{ge}$ is the quadratic Zeeman coefficient. The value of k is determined to be 52.13(9) $mHz/\mu T^2$ for the E2 transition, and −2.08(1) $mHz/\mu T^2$ for the E3 transition [32].

The static magnetic field at the ion position is derived from the frequency difference between the $^2S_{1/2}$ (F=0, $m_F=0$) → $^2D_{3/2}$ (F=2, $m_F=\pm2$) transitions. These transitions are highly sensitive to the magnetic field due to their first-order Zeeman effect, allowing the field magnitude to be precisely determined from the measured frequency splitting. Based on data collected over more than 48 hours, the average frequency difference is $\Delta v_{mF}$ =100797(44) Hz, with a peak-to-peak variation $\Delta v_{p-p}$ =284 Hz. The detailed evaluation procedure is provided in Ref. [47].

From the measured frequency splitting, the mean static magnetic field is calculated to be $B_{DC}$ =3.0024 μT, with a peak-to-peak fluctuation over the measurement period of $B_{DC\text{-}pp}$ =0.0085 μT. For the E3 transition, the fractional 2nd-order Zeeman shift is $-29.3 \times 10^{-18}$, with an uncertainty of $0.2 \times 10^{-18}$.

**Quadratic Zeeman Shift (AC)：** In addition to static magnetic fields, oscillating magnetic fields also perturb the hyperfine energy levels of $^{171}Yb^+$, giving rise to second-order Zeeman shifts in the E3 clock transition. These oscillating magnetic fields can be broadly categorized into two distinct types.

The first type is induced by 50 Hz alternating current. When the oscillation frequency is much lower than the Larmor precession frequency, the ion adiabatically follows the instantaneous magnetic field. The amplitude of this field can be estimated from the Zeeman linewidth broadening of the E2 transition [3,56-58]. For a 10 ms excitation pulse on the E2 transition, the theoretical linewidth is 79.87 Hz [58], whereas the measured linewidth of the $m_F$ = +2 Zeeman component is 210(10) Hz. A conservative estimate of the additional broadening, modeled with a Gaussian line shape, yields a rms magnetic field noise of 4.92(27) nT. The corresponding fractional frequency shift and its uncertainty are both below $1 \times 10^{-20}$.

The other type originates from the ion trap drive signal. In this work, we estimate the RF magnetic field at the trap center using an electrode model. Following the approach of Lewty et al. [59], a similar RF magnetic field model is established for our end-cap trap. To evaluate the effect of axial misalignment of the inner electrodes on both sides, the inner electrodes are approximated as semi-infinite wires, assuming that the charging current flows entirely along the RF electrodes. The capacitance of the electrode on one side is estimated to be 0.8 pF based on the model in Ref. [60]. When the lateral misalignment of the electrode reaches the maximum machining tolerance of 40 μm, the peak magnetic field at the trap center is 248 nT, corresponding to a fractional frequency shift of $2.2 \times 10^{-19}$. To obtain a more conservative estimate of the upper bound of the shift, we also consider the non-uniform current distribution caused by the eccentricity between the inner and outer electrodes. Under the worst-case scenario — where the eccentricities on both sides reach the maximum tolerance of 10 μm and the magnetic fields from both sides add in phase — the peak magnetic field is calculated to be 343 nT, with a fractional frequency shift of $4.2 \times 10^{-19}$.

**AC Stark Shift (Probe Beam)：** Due to the AC Stark effect, light fields induce frequency shifts of the clock transition [61]. The $Yb^+$ optical clock employs 370 nm, 935 nm, 760 nm, and 467 nm lasers. During clock interrogation, the 370 nm, 935 nm, and 760 nm lasers are blocked by mechanical shutters and AOMs, achieving optical isolation exceeding 70 dB (>100 dB for the 760 nm lasers), making their associated shift uncertainties negligible ($<1\times10^{-21}$).

The 467 nm E3 clock laser operates at powers ranging from 10 to 100 μW, producing a light shift on the order of several Hz. During clock operation, a dual-condition scheme is adopted: the clock laser power is alternately stabilized at two different values ( $P_H$ and $P_L$ ), with corresponding Rabi pulse durations are 300 ms and 400 ms, respectively. Given the linear dependence of the light shift on power, the zero-power clock transition frequency $f_0$ is derived from the measured frequencies $f_1$ and $f_2$ at $P_H$ and $P_L$ [3,57-58]:

$$f_0 = f_1 - \frac{1}{R-1}\left(f_2 - f_1\right) \tag{5}$$

where $R = P_2/P_1$. The type B uncertainty of $f_0$ is given by [3]

$$u_{f_0} = \frac{\Delta f}{f_0\left(R-1\right)^2}u_R \tag{6}$$

where $\Delta f = f_2 - f_1$, and $u_R$ arises from fluctuations in the high-to-low power ratio and detector nonlinearity.

During operation, the clock laser power is monitored in real time to determine the power ratio and its stability, as shown in Fig. 9. After correcting for the frequency shift induced by AOM chirp, the mean frequency difference between the two interrogation conditions is $\Delta f$ =2.9166 Hz for 300 ms and 400 ms pulses. The average power ratio is $R$ =1.956, and the instability of the measured power ratio is $1.3\times10^{-4}$.

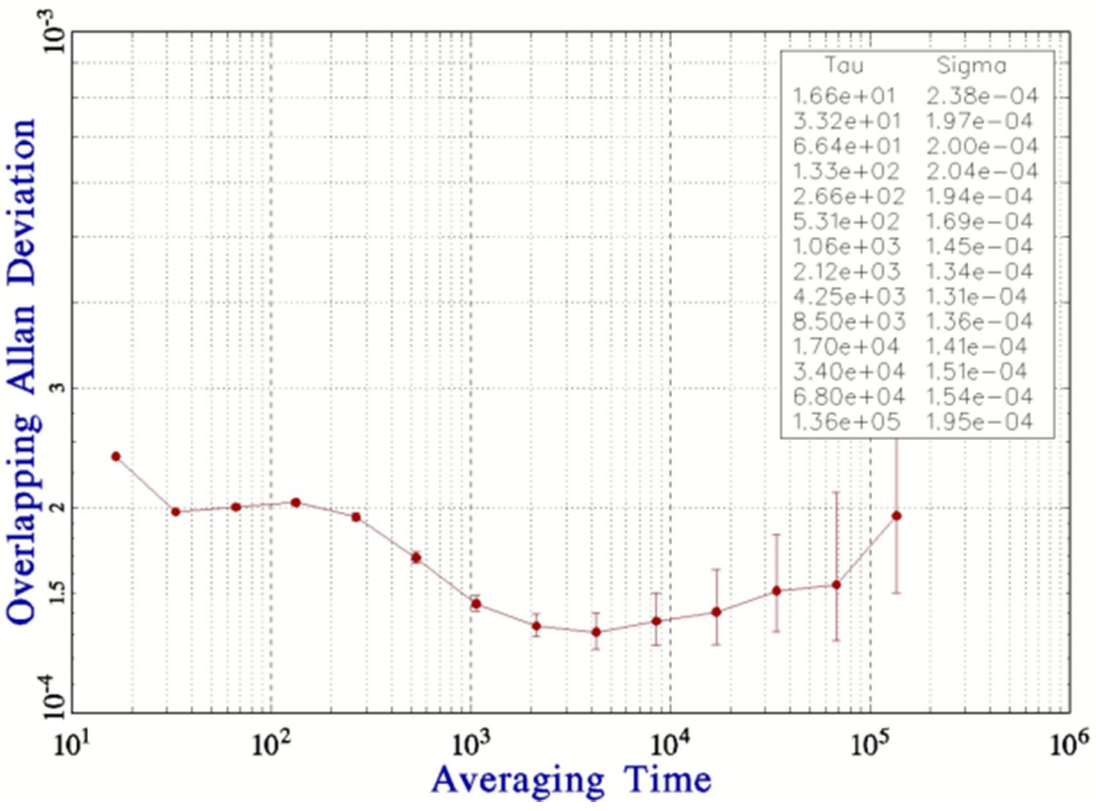

**Figure 9.** Allan deviation of the high-to-low voltage ratio.

When detector nonlinearity is considered, the light power $P$ and the voltage V measured by photodetector are related by:

$$P = a_0 + a_1V + a_2V^2 + \cdots \tag{7}$$

where $a_0$ is the dark offset, $a_1$ is the linear response coefficient, and $a_2$ is the nonlinear coefficient.

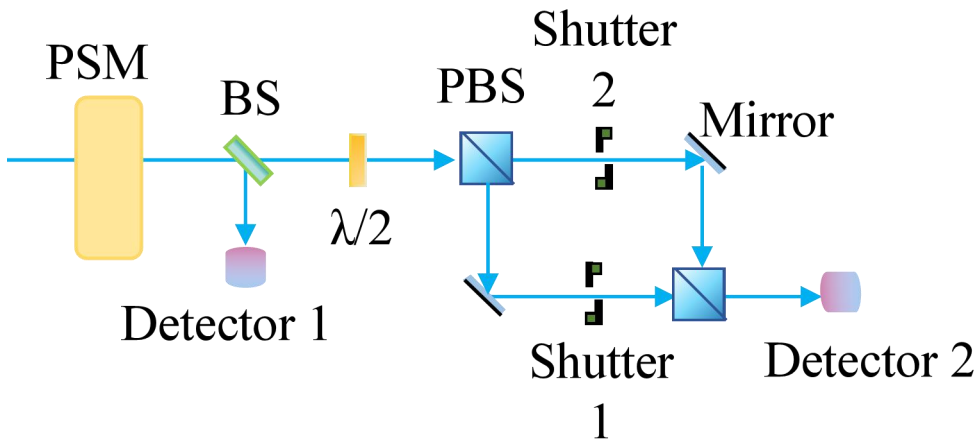

**Figure 10.** Schematic of the detector nonlinearity measurement setup. PSM, power stabilization module; BS, beam splitter; PBS, polarizing beam splitter.

**Table 1.** Measured voltages and corresponding laser powers at Detector 2 for the four shutter configurations.

| Shutter 1 | Shutter 2 | Detector 2 | Laser Power |
| --- | --- | --- | --- |
| OFF | OFF | $V_0$ | *0* |
| ON | OFF | $V_1$ | $P_1$ |
| OFF | ON | $V_2$ | $P_2$ |
| ON | ON | $V_3$ | $P_3$ |

Figure 10 shows the optical setup used to characterize detector nonlinearity: Detector 2 is the device under test, while Detector 1 is used to monitor the laser power. The laser power is stabilized using a power stabilization module. By sequentially and periodically switching shutters 1 and 2 on and off, the detector voltages for the four different states are measured, as listed in Table 1. For a given beam-splitting ratio, the laser power can be expressed as:

$$P_3 = P_1 + P_2 \tag{8}$$

Using Eq. (7), and neglecting third- and higher-order terms, Eq. (8) can be rewritten as:

$$0 = \left(V_3 - V_1 - V_2 + V_0\right) - k\left(V_3^2 - V_1^2 - +V_2^2 + V_0^2\right) \tag{9}$$

where k is the ratio of the nonlinear to linear response coefficients of the detector, given by:

$$k = -\frac{a_2}{a_1} \tag{10}$$

The value of k is determined by varying the rotation angle of the glass plate in the optical path, as shown in Fig. 11.

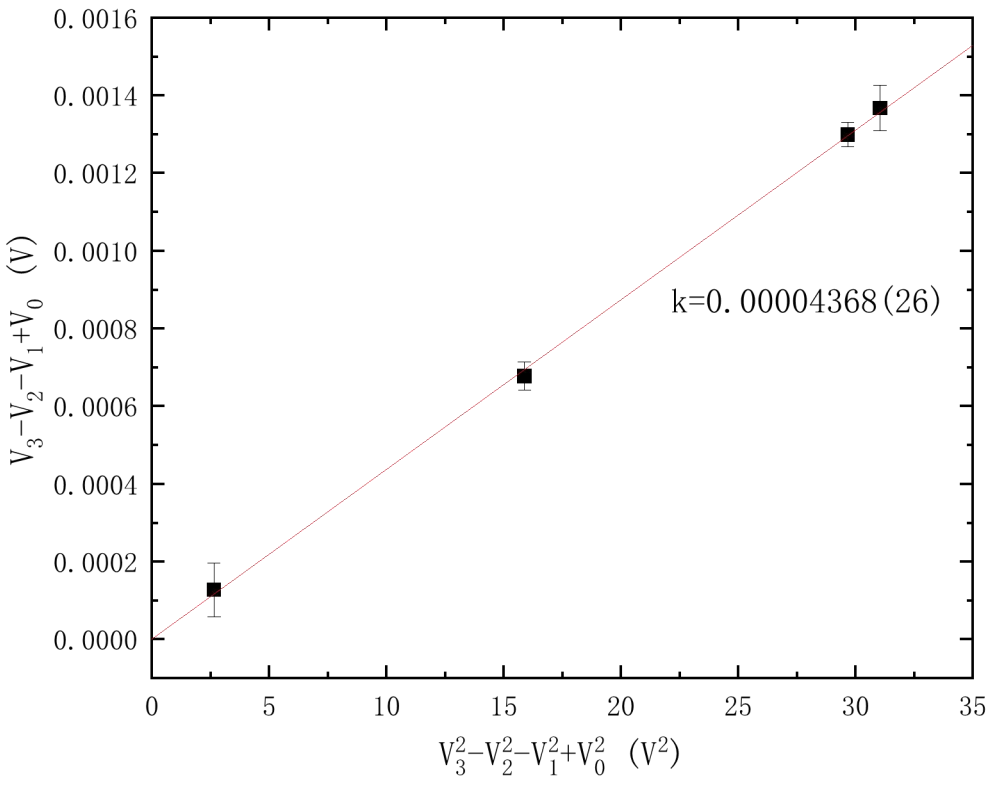

**Figure 11.** Measurement results for detector nonlinearity

During the operation of the optical clock at alternating high and low powers ($P_H$ and $P_L$), the detector voltages measured at high power ($V_H$) and low power ($V_L$) are used to obtain the high-to-low power ratio:

$$\begin{aligned} R &= \frac{P_H}{P_L} = \frac{a_1(V_H - V_0) + a_2(V_H^2 - V_0^2)}{a_1(V_L - V_0) + a_2(V_L^2 - V_0^2)} \\ &= \frac{(V_H - V_0) - k(V_H^2 - V_0^2)}{(V_L - V_0) - k(V_L^2 - V_0^2)} \end{aligned} \tag{11}$$

The uncertainty in the power ratio R arising from the uncertainty in the nonlinear coefficient k is $3.8\times10^{-6}$. Taking into account the uncertainty contributions from $V_H$, $V_L$, and $V_0$, the combined standard uncertainty of the power ratio used for zero-power extrapolation during clock operation is $5.2\times10^{-5}$.

The resulting combined uncertainty $u_R$ is $1.4\times10^{-4}$, corresponding to a fractional probe AC Stark shift uncertainty of $0.7\times10^{-18}$.

**Electric Quadrupole Shift (DC):** The electric-quadrupole shift is induced by the interaction between the atomic quadrupole moment and the electric-field gradient at the trap center and strongly depends on the orientation of the quantization axis. To evaluate this shift, a simplified orthogonal magnetic-field method was employed: three mutually orthogonal magnetic-field directions are generated together with an auxiliary non-orthogonal field. With a dual-condition locking scheme, we measure the E2 transition frequency differences between magnetic-field configurations, infer the electric-field gradient, and apply corrections for the associated quadratic Zeeman shifts. The uncertainty due to magnetic-field misalignment is quantified using a calibrated current-to-field model [58,62]. The resulting fractional electric-quadrupole shift for the $^2S_{1/2} \rightarrow {}^2F_{7/2}$ (E3) transition is $5.0\times10^{-18}$, with an associated fractional uncertainty of $1.1\times10^{-18}$ in the absolute frequency measurement. The detailed evaluation procedure is provided in Ref. [47].

**Electric Quadrupole Shift (AC):** Within the ion trap, the confining RF field gives rise to an AC electric-quadrupole shift. While the RF electric field vanishes at the trap center, the oscillating electric-field gradient remains nonzero. As the clock transition occurs between states of well-defined parity, the linear Stark effect vanishes. The oscillating electric-field gradient can nevertheless induce a frequency shift through the electric-quadrupole interaction. The corresponding fractional AC electric-quadrupole shift can be expressed as [51]:

$$\left\langle \frac{\Delta v_{RF}}{v} \right\rangle = -\frac{\Delta\alpha_{s1}^{dc}}{2hv}\left\langle E^2 \right\rangle = -\frac{\Delta\alpha_{s1}^{dc}}{2hv}\left(\frac{E_{RF}^2}{2} + \frac{m\Omega^2}{e^2}3k_BT\right) \tag{12}$$

The parameters $E_{RF}$ and T have been determined as part of the second-order Doppler shift evaluation. Based on Eq. (12), the fractional AC electric-quadrupole shift is $-2.5\times10^{-19}$ and its associated uncertainty is $0.2\times10^{-19}$.

**Collisional Shift:** The $Yb^+$ optical clock operates with a single ion confined in the trap, which may experience transient frequency changes due to collisions with background gas molecules [63]. According to the Langevin collision model [64], at a vacuum pressure of $10^{-8}$ Pa, the collision rate is approximately $3\times10^{-3}$ $s^{-1}$. The fractional frequency uncertainty arising from collisions with background gas (primarily $H_2$) is about $6\times10^{-19}$.

**Phase Chirp：** During clock operation, the clock laser is switched on and off by an AOM and a mechanical shutter. The dissipation of the RF power in the AOM crystal gives rise to transient temperature gradients upon switching, resulting in phase variations in the diffracted beam. Mechanical shutter operation can also induce acoustic vibrations that perturb the optical path length. These phase transients perturb the excitation dynamics of the ion during interrogation. A systematic asymmetry in the excitation probabilities at the two probe points displaces the zero crossing of the frequency discriminator, leading to a shift of the clock lock point.

To characterize the phase transients experienced by the ion, the interrogation beam transmitted through the trap is beaten with a reference beam derived from the same clock laser. As shown in Fig. 3, phase-noise cancellation is implemented at this detection point to suppress optical phase fluctuations at the ion. This configuration captures phase perturbations associated with AOM1, mechanical shutter, and free-space beam delivery. With AOM1 operated at 300 MHz, the resulting beat-note is down-converted to approximately 10 kHz using a direct digital synthesizer (DDS). All RF sources are referenced to a common hydrogen maser.

The temporal evolution of the optical phase is extracted from the down-converted beat note via in-phase and quadrature (IQ) demodulation (Fig. 12). The measured temporal profiles are incorporated into the time-dependent Schrödinger equation (TDSE) to numerically calculate the excitation probabilities at the two half-maximum (FWHM) points of the resonance for interrogation durations of 400 ms and 300 ms. [65-66]. The resulting deviations from the ideal excitation probabilities yield a perturbation $\Delta p$ to the discriminator signal, from which the corresponding frequency shift is derived using the discriminator slope (Eq. 13) [65]

$$\Delta \nu = \frac{1}{1.516} \frac{\Delta p}{2p_{\text{max}}} \text{FWHM} \quad (13)$$

where the $p_{\text{max}}$ is the peak excitation probability.

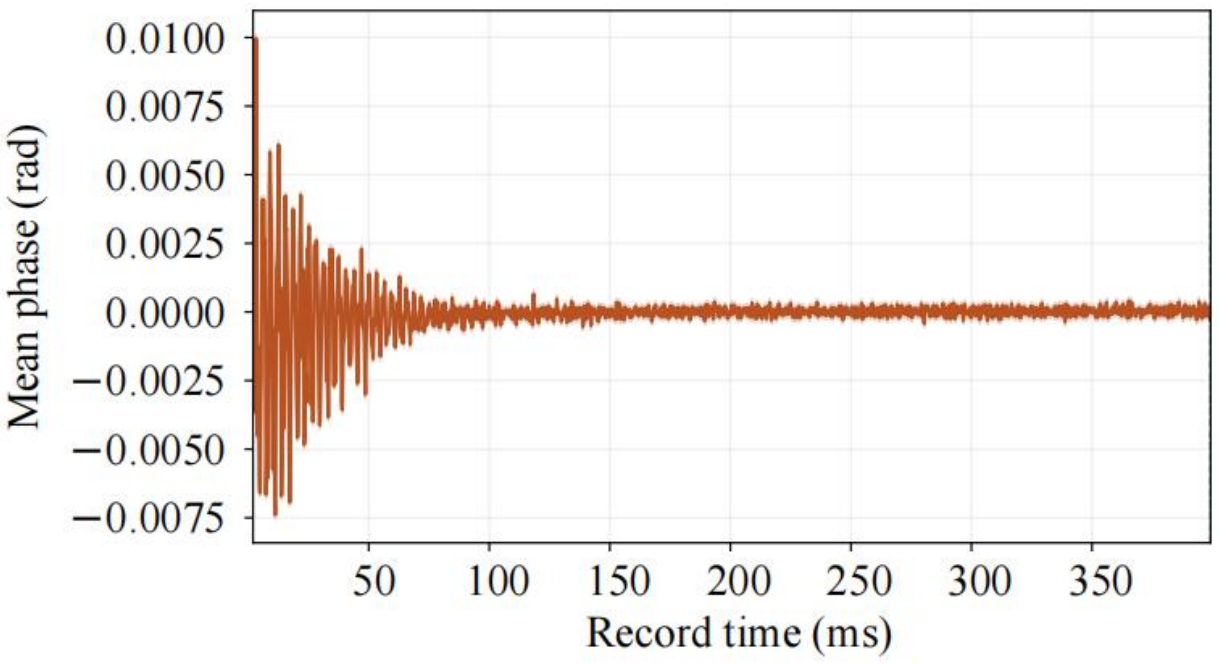

**Figure 12** Optical phase extracted from the measured beat note via IQ demodulation. The pronounced ringing observed in the first half of the traces arises from vibrations induced by the mechanical shutter.

Owing to the different AOM drive powers required for the two interrogation durations, the phase-chirp-induced frequency shifts are evaluated independently. Continuous measurements over 1 h yield fractional frequency shifts of $0.7 \times 10^{-18}$ and $1.2 \times 10^{-18}$ for the 400 ms and 300 ms interrogation pulses, respectively, with an uncertainty of $0.02 \times 10^{-18}$ in both cases.

The locked frequency at each interrogation power is corrected for the corresponding phase-chirp-induced shift prior to extrapolating to zero probe power. Consequently, the residual phase-chirp shift is taken to be zero, and an uncertainty of $0.02 \times 10^{-18}$ is assigned to the phase-chirp contribution in the uncertainty budget.

**Servo Error:** In addition to external electromagnetic fields and relativistic effects, the output frequency of the clock depends on the servo loop algorithm. Drifts in the clock laser frequency and magnetic field strength both contribute to servo errors.

In the experiment, servo errors are suppressed through the following four measures: 1. Active compensation of the clock laser drift is implemented based on feedback data to account for variations in the drift rate of the ultra-stable laser caused by cavity aging and temperature fluctuations. 2. A Thue–Morse sequence[67] is employed in the clock interrogation cycle to further cancel residual effects of the clock laser drift. 3. A PI algorithm is implemented to compute feedback corrections, thereby compensating for laser drift and reducing steady-state lock-point shifts arising from finite feedback gain. 4. The initial 30 minutes of data are discarded following lock acquisition to allow the servo loop to reach steady-state operation.

Based on 380 hours of historical lock data, a Monte Carlo simulation involving fitting [3,68] was performed, followed by zero-power extrapolation incorporating the actual power ratio. The results yield a fractional servo error of $0.06 \times 10^{-18}$ with a corresponding uncertainty of $0.09 \times 10^{-18}$.

Table 2 summarizes the systematic frequency shifts and their Type B uncertainties for the single-ion $Yb^+$ E3 clock.

**Table 2.** The Type B uncertainty budget of the E3 clock transition frequency of $^{171}Yb^+$.

| Systematic effect | $\Delta\nu/\nu_0(10^{-18})$ | $\sigma/\nu_0(10^{-18})$ |
| --- | --- | --- |
| Second-order Doppler | -0.9 | 0.06 |
| Blackbody radiation | -70.0 | 2.0 |
| Quadratic Zeeman (DC) | -29.3 | 0.2 |
| Quadratic Zeeman (AC) | 0 | 0.4 |
| AC Stark—probe beam | 4750.3* | 0.7 |
| Electric quadrupole (DC) | 5.0 | 1.1 |
| Electric quadrupole (AC) | -0.3 | 0.02 |
| Background gas collisions | 0 | 0.6 |
| Phase chirp | 0 | 0.02 |
| Servo offset | 0.06 | 0.09 |
| Total | 4654.9 | 2.5 |

* Fractional frequency shift for a clock interrogation time of 400 ms.

## 5. Absolute Frequency Measurement

Figure 13 shows the experimental setup for the absolute frequency measurement of the $^{171}Yb^+$ optical clock. The repetition rate $f_r$ and carrier-envelope offset frequency $f_{ceo}$ of the femtosecond fiber laser frequency comb are locked to signals generated by a DDS referenced to a hydrogen maser. The 934 nm fundamental of the E3 clock laser is beaten against the optical frequency comb, and the resulting beat frequency $f_b$ is measured with a frequency counter. The frequency of the hydrogen maser is measured in real time against the NIM6 caesium fountain clock, with $r_1$ denoting the fractional frequency offset between the two clocks. The fractional frequency offset of NIM6 relative to Coordinated Universal Time (UTC) over the measurement month is denoted by $d_{\text{NIM6-TAI}}$, while $d_{\text{TAI-PFSs}}$ denotes the fractional frequency offset of UTC relative to the ensemble of caesium fountains contributing to the calibration of International Atomic Time (TAI) as primary frequency standards (PFSs). The frequency of the $^{171}Yb^+$ E3 transition can then be expressed as:

$$\begin{aligned} f_L &= \left[ 2 \times \left( N f_r + 2 f_{ceo} + f_b - f_{AOM2} \right) + f_{AOM1} \right] \\ &\times \left( 1 - r_1 - d_{NIM6-TAI} - d_{TAI-PFSs} + \frac{\Delta \nu_{redshift}}{\nu_0} - \frac{\Delta \nu}{\nu_0} \right) \end{aligned} \tag{14}$$

where $f_{AOM1}$ and $f_{AOM2}$ are the drive frequencies of AOM 1 and AOM 2, respectively. $\Delta v_{redshift}$ respectively denotes the gravitational red shift arising from the height difference between the $^{171}Yb^+$ optical clock and the NIM6 caesium fountain clock, and $\Delta v$ denotes the total systematic frequency shift of the optical clock included in the Type B uncertainty budget.

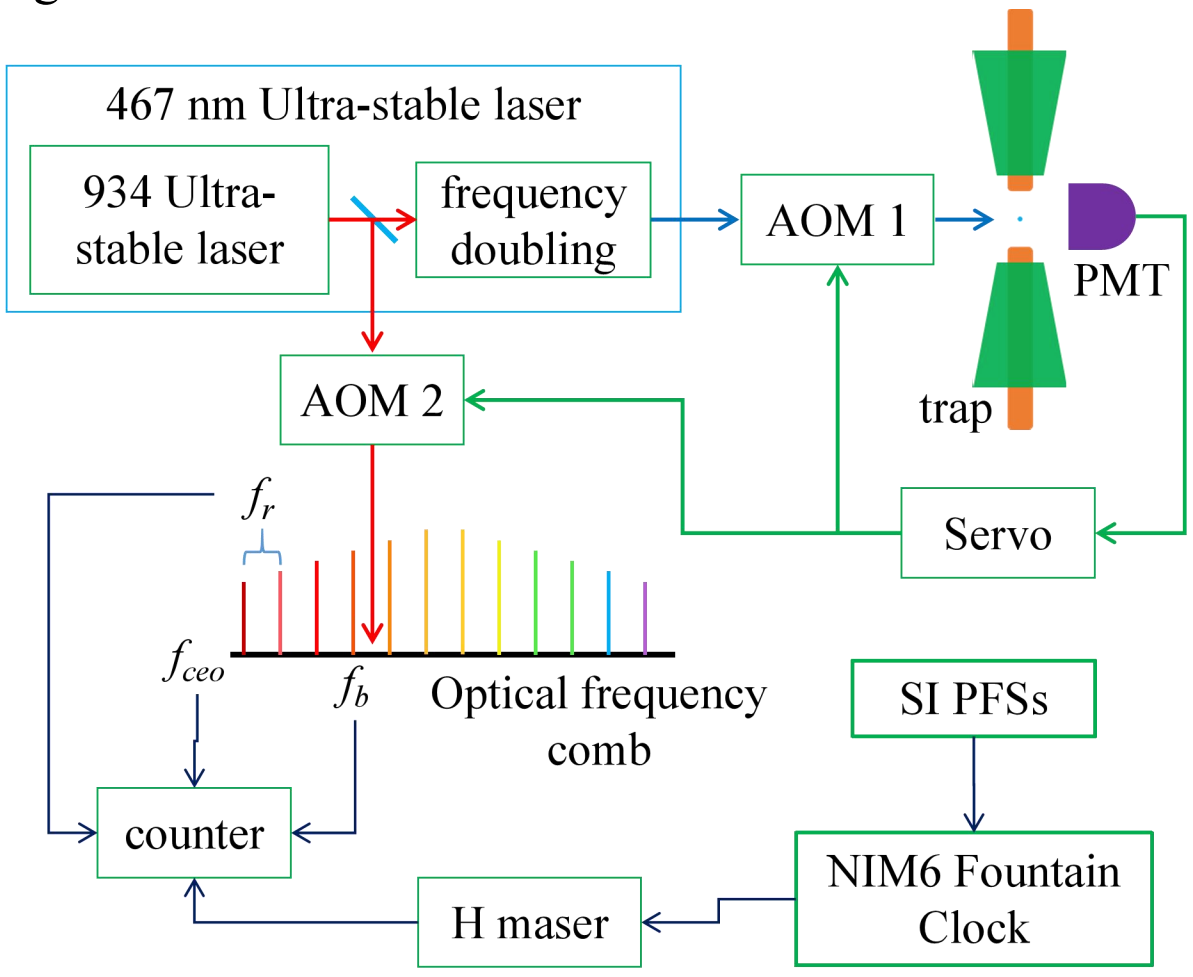

**Figure 13** Schematic diagram of the absolute frequency measurement structure.

The absolute frequency measurements of the $Yb^+$ E3 transition were conducted, during the period from June 2 to June 18. Throughout this campaign, the NIM-Yb+1 optical clock achieved an 81% uptime. Figure 14 shows the time series of the measured $^{171}Yb^+$ E3 transition frequency. Before applying the correction for the hydrogen maser frequency offset, the mean transition frequency measured with the optical frequency comb was 642,121,496,772,668.64 Hz. The combined fractional uncertainty contribution from the optical frequency comb and the AOMs in the measurement chain was below $0.1 \times 10^{-16}$.

The NIM6 measurement data were restricted to the periods of NIM-Yb+1 operation, yielding a fractional frequency offset of $r_1 = 3.1450 \times 10^{-14}$.between the hydrogen maser and NIM6. The frequency instability of NIM6 is shown in Fig. 15. The corresponding Type A standard uncertainty was $2.6 \times 10^{-16}$.

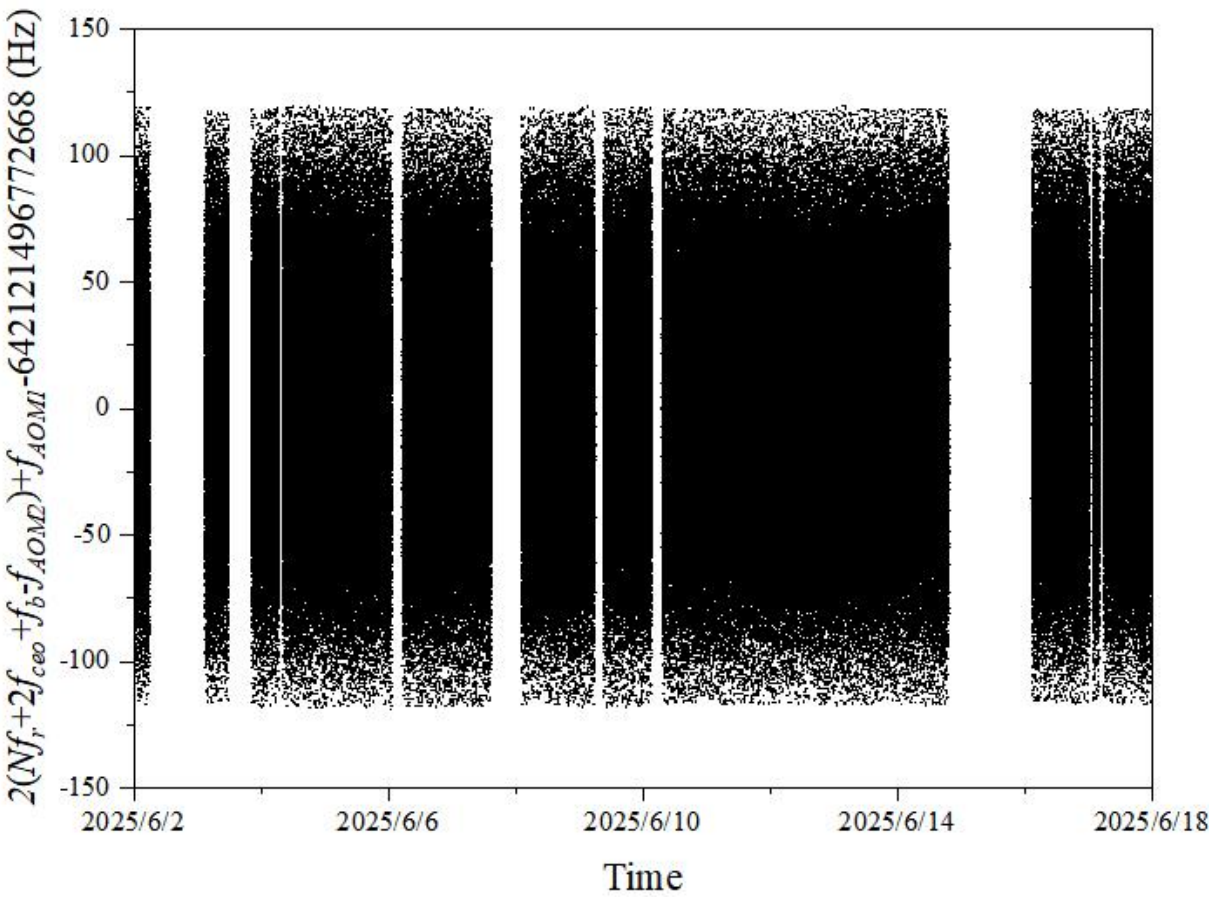

**Figure 14** Time series of the $^{171}Yb^+$ E3 transition frequency measured with the optical frequency comb before correction for the hydrogen maser frequency offset.

Since the gravitational red shift has been accounted for in the Type B uncertainty budget of the NIM6 fountain clock, a correction was applied only for the altitude difference of -0.503(8) m between NIM6 and NIM-Yb+1, which are located on the same floor within the same building. This altitude difference corresponds to a relativistic gravitational redshift correction of $-0.55 \times 10^{-16}$ [69] with a fractional uncertainty of $9 \times 10^{-19}$.

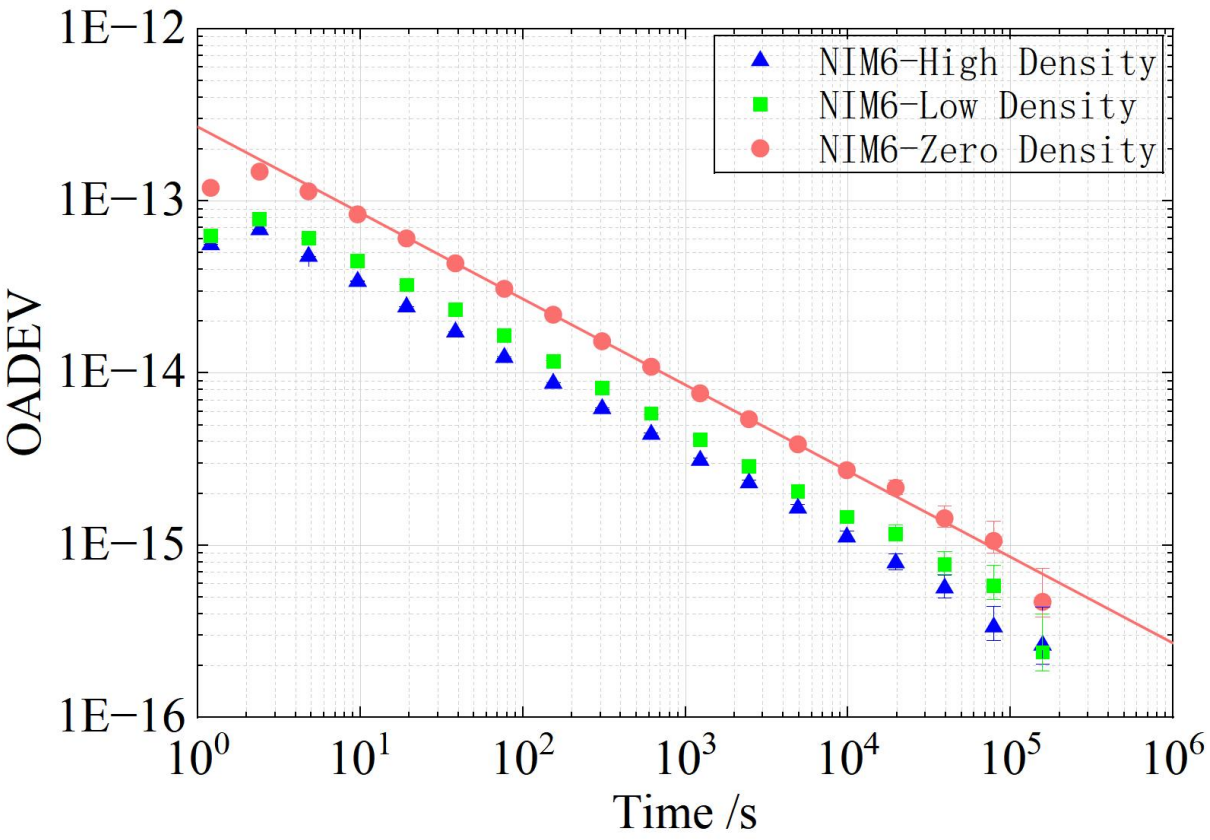

**Figure 15.** Allan deviation of the NIM6 caesium fountain clock over the measurement campaigns of the NIM-Yb+1 optical clock.

Figure 16 shows the time intervals used to calculate the corresponding frequency ratios. Owing to its negligible long-term frequency drift, the NIM6 caesium fountain clock served as a flywheel oscillator, thereby establishing traceability of the measured optical frequency to the international ensemble of PFSs。

Based on the noise model of NIM6 [17], the uncertainty contribution arising from the fountain clock's dead time during MJD 60824－60854 was evaluated which is 1.3E-16. The fractional frequency offset between NIM6 and TAI was obtained from Circular T [70]. The fractional frequency offset of TAI relative to the PFS ensemble was determined to be $-0.5×10^{-16}$ by calculating the weighted mean of the individual frequency offsets using the normalized weights of the caesium fountains reported in Circular T.

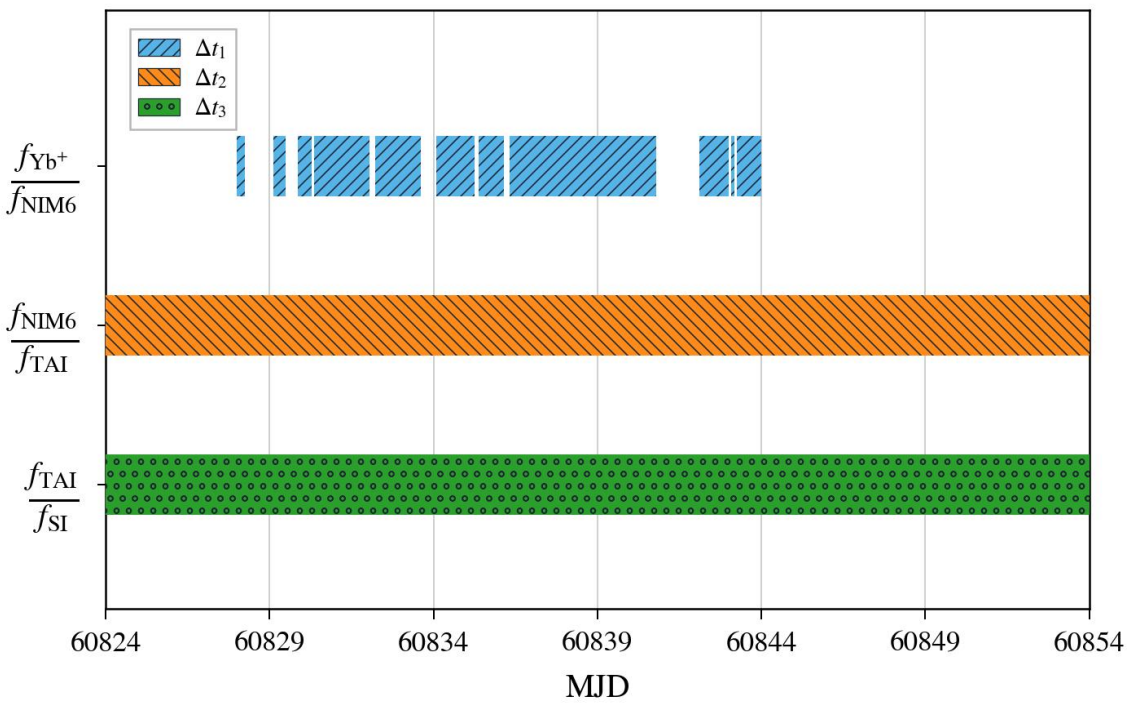

**Figure 16.** Time intervals for the computation of the corresponding frequency ratios. Δt1 is the simultaneous uptime of the $^{171}Yb^+$ ion optical clock and frequency comb during the June 2025 measurement campaign. Δt2 is the uptime of the NIM6 cesium fountain clock, while Δt3 covers the one-month TAI evaluation period.

**Table 3.** Values and uncertainties associated with each ratio that contributes to the absolute frequency calculation of the E3 transition of $^{171}Yb^+$ over the period MJD 60 824 – 60 854 (June 2025). $R_0 = f_0/(1\ Hz)$ = 642,121,496,772,645.18 Hz/Hz, where $f_0$ is the recommended frequency of the E3 transition approved by the International Committee for Weights and Measures (CIPM) in 2025.

| Ratio | Contribution | $(r/r_0 - 1)\ [10^{-16}]$ | Relative standard uncertainty $[10^{-16}]$ |
| --- | --- | --- | --- |
| $\frac{f_{Yb^+,\ \Delta t1}}{f_{NIM6,\ \Delta t1}}$ | $Yb^+$(H maser)/$R_0$ | 365.31 | ＜0.1 |
| | Yb+ systematics ($-\Delta v/v_0$) | -46.55 | 0.025 |
| | Relativistic redshift ($-\Delta v_{redshift}/v_0$) | 0.55 | 0.009 |
| | H maser /NIM6 ($-r_1$) | -314.50 | 2.6 |
| $\frac{f_{NIM6,\ \Delta t1}}{f_{NIM6,\ \Delta t2}}$ | Dead time | 0 | 1.3 |
| $\frac{f_{NIM6,\ \Delta t2}}{f_{TAI,\ \Delta t3}}$ | NIM6 to TAI ($d_{NIM6-TAI}$) | -3 | 1.6 |
| $\frac{f_{TAI}}{f_{SI}}$ | TAI to PFSs ($d_{TAI-PFSs}$) | 0.5 | 1.1 |
| $\frac{f_{Yb^+}}{f_{SI}}$ | Total | 2.3 | 3.5 |

The individual ratio contributions are shown in Table 3. The fractional uncertainty of the absolute frequency measurement is $3.5×10^{-16}$. After applying the relevant frequency corrections, the absolute frequency of the E3 transition was determined to be 642,121,496,772,645.33(22) Hz. Figure 17 compiles the historical measurement data [3,25,32,71-75]. The present measurement is in agreement with previous values within the stated uncertainties.

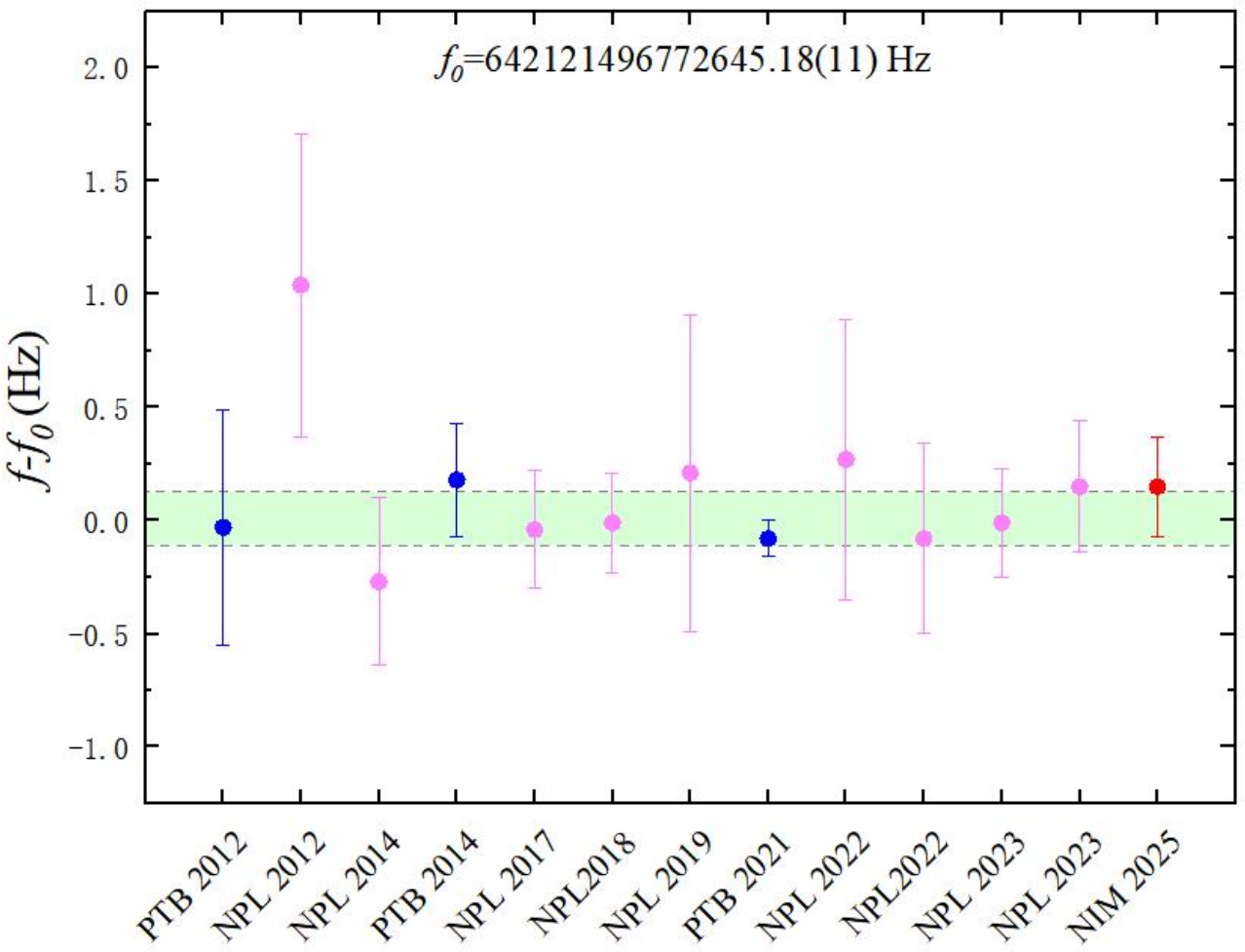

**Figure 17.** Comparison of absolute frequency measurements of the $^{171}Yb^+$ E3 clock transition.

## 6. Conclusions

The National Institute of Metrology (NIM) has successfully constructed a single-ion $^{171}Yb^+$ optical clock (NIM-Yb+1) and completed a comprehensive evaluation of its systematic uncertainties. The experimental setup, including the end-cap ion trap and two clock laser systems, enables high-precision interrogation of the E3 transition. All major systematic effects have been quantitatively assessed. The total fractional systematic frequency shift of the E3 transition is $4654.9×10^{-18}$ (dominated by the uncorrected probe AC Stark shift before extrapolation), with a combined fractional systematic uncertainty of $2.5×10^{-18}$. The absolute frequency of the E3 transition in ytterbium ions was determined to be 642,121,496,772,645.33(22) Hz by linking the optical clock to the international reference ensemble via the NIM6 cesium fountain clock. This work provides a foundation for NIM-Yb+1 to participate in international frequency comparisons and contributes to efforts toward the future redefinition of the second.

## Acknowledgments

This work is supported by the Innovation Program for Quantum Science and Technology (Grant No. 2021ZD0300901).

The authors gratefully acknowledge Dr. Ekkehard Peik, Dr. Nils Huntemann and Dr. Jian Jiang for providing the ion

trap and for their valuable support throughout the development of the optical clock.

The authors particularly wish to thank Tianchu Li (1945-2022) for major and invaluable contributions to the development of the NIM-Yb+1 ytterbium ion optical standard.

**Disclosures**. The authors declare no conflicts of interest.